\documentclass[conference]{IEEEtran}
\IEEEoverridecommandlockouts
\usepackage{cite}
\usepackage{amsmath,amssymb,amsfonts}
\usepackage{algorithmic}
\usepackage{graphicx}
\usepackage{textcomp}
\usepackage{xcolor}
\usepackage{booktabs}
\usepackage{multirow}
\usepackage{hyperref}
\hypersetup{colorlinks=true, linkcolor=black, citecolor=black, urlcolor=blue}
\def\BibTeX{{\rm B\kern-.05em{\sc i\kern-.025em b}\kern-.08em
    T\kern-.1667em\lower.7ex\hbox{E}\kern-.125emX}}
\begin{document}
\def\IEEEbibitemsep{0pt plus 0.3pt}

\title{Hierarchical Probing of Cognitive Biomarkers: Acoustic-Phonetic Signal Extraction in Speech Transformers}

\author{
\IEEEauthorblockN{
Kabir Murjani\IEEEauthorrefmark{1},
Parth Vyas\IEEEauthorrefmark{1},
Akshita Abrol\IEEEauthorrefmark{2},
Rajesh Gupta\IEEEauthorrefmark{3},
Sudeep Tanwar\IEEEauthorrefmark{3},
Daniel Wang Zhengkui\IEEEauthorrefmark{2},
Ian McLoughlin\IEEEauthorrefmark{2}
}
\IEEEauthorblockA{
\IEEEauthorrefmark{1}Department of Electrical Engineering and Department of Computer Science and Engineering, Nirma University, India
}
\IEEEauthorblockA{
\IEEEauthorrefmark{2}Singapore Institute of Technology, Singapore
}
\IEEEauthorblockA{
\IEEEauthorrefmark{3}Department of CE-AI and Big Data, Marwadi University, India
}
\thanks{Corresponding author: Akshita Abrol, akshita.abrol@singaporetech.edu.sg.}
}

\maketitle

\begin{abstract}
Spontaneous speech conveys acoustic biomarkers as well as temporal cues that have been shown relevant to detecting cognitive decline. 
Detection systems typically employ large self-supervised pre-trained foundation models as feature extractors, to overcome data scarcity issues.
Two unresolved issues with using such models are the importance of silence to the detection task, and the optimal layer-wise semantic level of feature embeddings.
This paper firstly conducts layer probing on the efficacy of the twelve transformer layers of wav2vec~2.0, and secondly compares silence inclusion with ablation (removal of non-speech intervals), on the DementiaBank Pitt Corpus dementia detection task.
Specifically, we extract frozen hidden states, temporally pooled via mean-variance aggregation, with regularized logistic regression and linear support vector machines under a speaker-independent five-fold cross-validation. 
Non-speech intervals exceeding 0.5~seconds are either retained or are excised using a neural voice activity detector. 
Results indicate that the diagnostic signal peaks at the sixth transformer layer, while silence ablation yielded small improvements over unablated speech for the logistic-regression probe at most layers, although the effect is configuration-dependent rather than uniform.
%. Silence-ablated speech at this depth achieved a 0.736 ROC-AUC, 0.720 F1, and 0.678 accuracy, slightly outperforming natural speech, which peaked at the same layer with a 0.733 ROC-AUC. Silence ablation yielded consistent improvements across most layers, with the largest gains at layers four and five (up to +0.022 AUC). We show 
These results suggest that mid-depth transformer embeddings, rather than the commonly used final layer, are the most discriminative for cognitive impairment, consistent with the hypothesis that they carry stronger paralinguistic information. Furthermore, silence ablation can modestly benefit detection performance.
% though the gain is small and not yet statistically established.
\end{abstract}


\section{Introduction}

Alzheimer's disease and related dementias affect over 55 million people worldwide, a figure projected to triple by 2050 \cite{who2023dementia}. Early detection is an important clinical priority, yet gold-standard diagnosis still relies on expensive neuroimaging or invasive cerebrospinal fluid assays that remain inaccessible in resource-limited settings \cite{livingston2020dementia}. Speech, by contrast, is free, non-invasive, and collectible remotely. Clinicians have long observed that patients with Alzheimer's disease exhibit paralinguistic cues. These include word-finding pauses, simplified syntax, and reduced lexical richness during picture-description tasks \cite{fraser2016linguistic}. Whether this can be automatically assessed with sufficient reliability to support screening at scale, remains an open question.

Prior computational work has relied on handcrafted acoustic features, including eGeMAPS, ComParE, and i-vectors, fed to ensemble classifiers, achieving accuracies near 78\% on curated, age-matched subsets \cite{luz2021detecting, balagopalan2020bert}. Other handcrafted 
descriptors, such as fractal-dimension measures of nonlinear speech dynamics, have shown 
similar promise for related classification tasks like affect estimation 
\cite{abrol2021fractal}. These pipelines require domain expertise for feature design, and their robustness to unseen clinical populations remains contested. A representation learned directly from raw audio , without manual feature engineering, could help sidestep these limitations.

Self-supervised speech foundation models are a practical alternative. Among them, wav2vec 2.0, self-supervised on 960 hours of LibriSpeech, has become a widely adopted backbone for downstream tasks spanning speaker verification, emotion recognition, and more \cite{baevski2020wav2vec}. Yet most studies that apply wav2vec 2.0 to clinical speech treat the model as a monolithic feature extractor, pooling only the final-layer output before feeding it to a classifier \cite{huang2024depression}. 
This practice ignores evidence from computational linguistics that different transformer layers encode qualitatively different semantic information. Systematic probing has shown that lower layers of speech SSL models capture acoustic-phonetic detail while upper layers converge toward lexical-semantic content \cite{pasad2021layer}. For dementia detection, where the relevant signal spans phonation quality, hesitation patterns, and articulatory precision, the optimal layer is unlikely to be the last one.

A second open question concerns silence. Hesitation pauses exceeding half a second are a well-documented clinical marker of Alzheimer's disease~\cite{pistono2016pauses}. One might therefore assume that preserving these pauses in the input strengthens detection. 
However models pre-trained on an ASR task tend to ignore silences (apart from as word boundary markers).
Prolonged silences produce near-zero layer activations that degrade a pooled embedding. No prior work, to our knowledge, has directly compared continuous versus silence-ablated speech in a controlled wav2vec 2.0 probing framework.

\subsection{Research Contributions}
The core contributions of this paper are as follows:
\begin{itemize}
\item A layer-wise probing analysis across all twelve transformer layers of wav2vec~2.0 for dementia classification, evaluated under speaker-independent cross-validation on the full, unbalanced DementiaBank Pitt Corpus.
\item A controlled comparison between continuous and silence-ablated speech, showing that excising extended pauses via neural VAD yields small, mostly consistent gains for mean-variance pooling.
\end{itemize}
Unlike prior approaches that collapse wav2vec~2.0 into a single feature vector, our layer-wise analysis identifies at which depth the most discriminative representations for cognitive impairment emerge within the model hierarchy.

%================================================
\section{Related works}

\subsection{Acoustic approaches to dementia detection}

Computational detection of dementia from speech dates back at least to early work using vocal features from memory clinic tasks to distinguish healthy controls from patients with mild cognitive impairment \cite{konig2015automatic}. The ADReSS and ADReSSo shared tasks standardized evaluation on DementiaBank subsets with age-and-gender matched cohorts \cite{luz2020alzheimer, luz2021detecting}. Top-performing systems in those challenges relied on fused acoustic-linguistic pipelines: BERT embeddings combined with eGeMAPS features achieved 85.4\% accuracy on the matched ADReSS set \cite{nasreen2021alzheimer}, and x-vectors paired with linguistic features from automatic transcripts showed comparable promise \cite{pompili2020pragmatic}. A direct comparison of acoustic and linguistic modalities on DementiaBank found that BERT-based text features slightly outperformed acoustic features in isolation \cite{balagopalan2020bert}.

These results are encouraging but carry an important caveat. They were obtained on a manually balanced 156-sample subset. When evaluated across the full unbalanced Pitt Corpus, performance drops considerably. Temporal-difference features on the full corpus yield only 72--76\% accuracy~\cite{martinc2021temporal}. Our work uses the entire corpus with no exclusions, applying strict speaker-independent folds to prevent segment-level leakage across subjects.

\subsection{Self-supervised speech representations}

Self-supervised learning (SSL) has reshaped how speech processing systems are built. CPC \cite{oord2018representation}, HuBERT \cite{hsu2021hubert}, and wav2vec 2.0 \cite{baevski2020wav2vec} learn general-purpose representations by predicting masked portions of the speech signal. Among these, wav2vec 2.0 pre-trained on LibriSpeech remains the most widely adopted baseline. Wav2vec~2.0 has been applied to depression detection by pooling the final hidden layer, with moderate AUC improvements over eGeMAPS \cite{huang2024depression}. HuBERT has similarly been explored for Alzheimer's detection on the ADReSS set, though again with a single pooled layer \cite{pan2021using}. Systematic probing of speech SSL models for other tasks has shown that intermediate layers contain phonetic information while deeper layers encode more abstract linguistic content \cite{pasad2021layer}. Our study applies this insight to a clinical task, probing every layer individually.

\subsection{Silence and hesitation as diagnostic markers}

Hesitation phenomena have long interested psycholinguists. Pauses during connected speech have been shown to correlate with hippocampal volume in early Alzheimer's patients \cite{pistono2016pauses}. Pause-based features used alongside spectral descriptors yielded above-chance classification from pause ratios alone \cite{toth2018speech}. However, the question of whether preserving or removing silences helps a self-supervised representation from a pre-trained foundation model has not been addressed. We thus construct a controlled comparison using a neural VAD~\cite{silero2021vad} to ablate pauses, testing the hypothesis that silence-stripping concentrates the voiced signal to improve embedding classification efficacy.

\begin{figure*}[t]
\centering
\includegraphics[width=\textwidth]{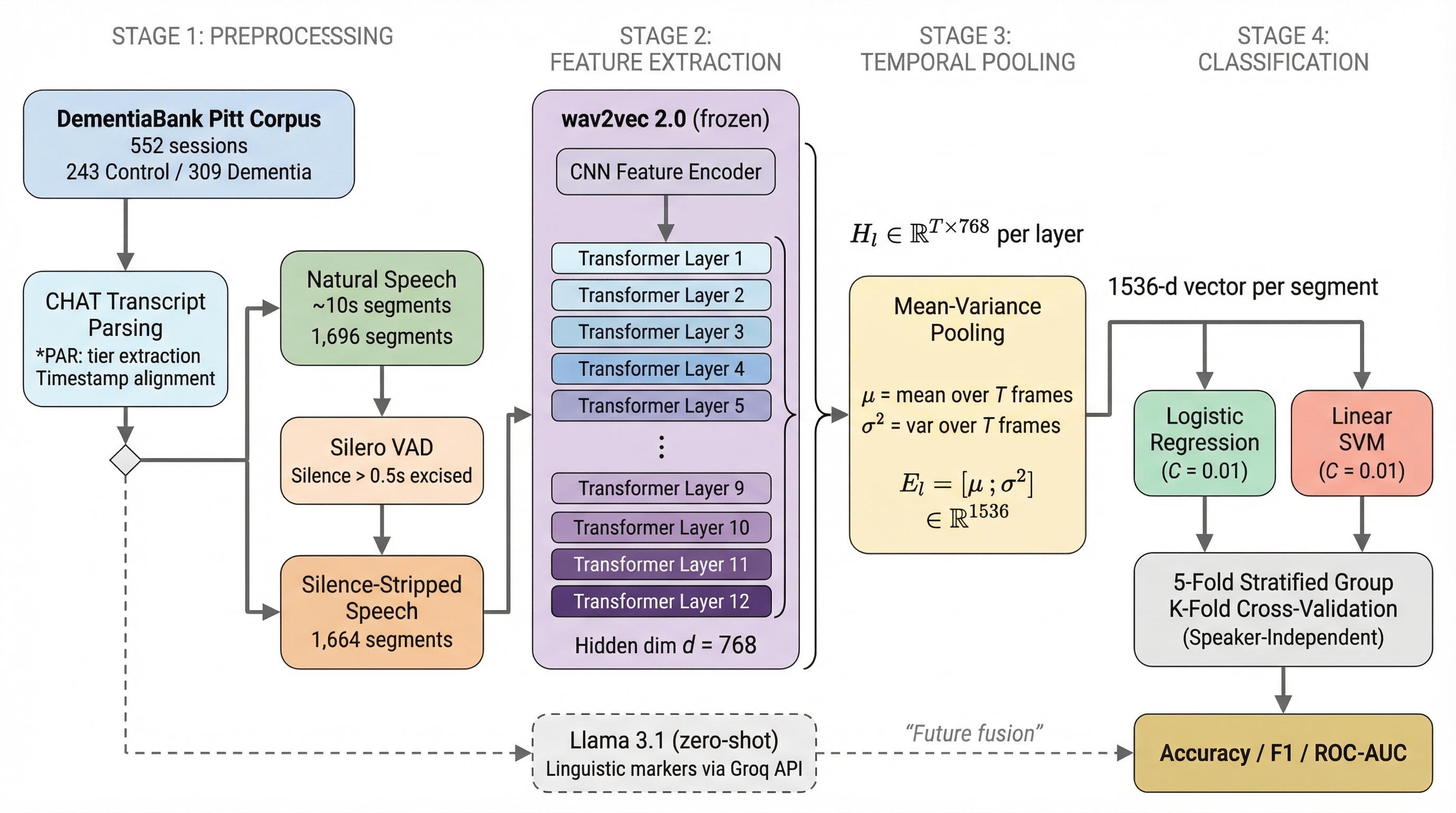}
\caption{System architecture. Audio from the Pitt Corpus is processed through two parallel conditions (natural and silence-ablated). Both pass through a frozen wav2vec 2.0 encoder, and hidden states from each of the 12 transformer layers are pooled into 1536-d vectors for linear probing.}
\label{fig:architecture}
\end{figure*}

\section{Methodology}

Fig.~\ref{fig:architecture} illustrates the pipeline. It consists of four stages: preprocessing, silence ablation, representation extraction, and classification.

\subsection{Dataset and preprocessing}

The DementiaBank Pitt Corpus \cite{becker1994natural} contains audio recordings of the Cookie Theft picture-description task from 552 sessions (243 healthy control, 309 dementia). Each session is accompanied by a CHAT-format transcript with millisecond-level timestamps.

Participant-only speech was isolated by parsing the \texttt{*PAR:} tiers and extracting timestamp-aligned intervals from the corresponding audio files. The investigator's speech, coded under separate speaker tiers, was discarded. All audio was resampled to 16\,kHz mono. Contiguous intervals were merged, and the resulting participant audio was segmented into chunks of approximately 10 seconds (minimum 5\,s, maximum 15\,s) to match the temporal granularity expected by the transformer encoder. This process yielded 1,696 segments.

\subsection{Silence ablation via voice activity detection}

The Silero VAD model \cite{silero2021vad} was applied to construct the silence-stripped condition. Silero is a compact neural network trained for frame-level speech/non-speech classification. For each segment, the model produces a per-frame speech probability $P_{\text{speech}}(t)$. Contiguous non-speech regions exceeding 500\,ms were excised; shorter pauses between words were retained. The remaining voiced frames were concatenated:
\begin{equation}
X_{\text{ablated}} = \bigoplus \big\{ X_{[t_a, t_b]} \mid P_{\text{speech}}(t) \geq 0.5,\; (t_b - t_a) > \tau_{\min} \big\}
\label{eq:vad}
\end{equation}
where $\bigoplus$ denotes temporal concatenation and $\tau_{\min} = 500$\,ms is the minimum silence duration for excision. In practice, the Silero VAD's \texttt{min\_silence\_duration\_ms} parameter controls this threshold directly. The speech-probability threshold was fixed at $0.5$ and \texttt{min\_silence\_duration\_ms} at $500$ for every segment. No minimum length was re-imposed on the concatenated voiced audio, and the 32 segments in which the VAD detected no speech were discarded rather than zero-padded. This produced 1,664 silence-ablated segments.
%**IVM: this is 32/1664=2 percent. This isn't much, likely to have only a tiny effect!!

\subsection{Wav2Vec 2.0 layer-wise embedding extraction}

A frozen-representation probing paradigm was adopted using the \texttt{facebook/wav2vec2-base} checkpoint \cite{baevski2020wav2vec}, obtained through self-supervised pre-training on 960~hours of LibriSpeech without ASR fine-tuning. The model consists of a convolutional feature encoder followed by $L=12$ transformer layers with hidden dimension $d=768$.

For a given audio input $X$, the CNN encoder produces latent features that are subsequently processed by the transformer stack. The hidden state $H_l \in \mathbb{R}^{T \times d}$ was extracted at each layer $l \in \{1, 2, \dots, 12\}$, where $T$ is the number of output frames. Since downstream classifiers require fixed-dimensional inputs, temporal mean-variance pooling was applied:
\begin{equation}
\mu_l = \frac{1}{T} \sum_{t=1}^{T} h_{l,t}, \quad \sigma_l^2 = \frac{1}{T} \sum_{t=1}^{T} (h_{l,t} - \mu_l)^2
\label{eq:pooling}
\end{equation}
\begin{equation}
E_l = [\mu_l \;;\; \sigma_l^2] \in \mathbb{R}^{2d}
\label{eq:embedding}
\end{equation}

Each segment is thus represented by a 1,536-dimensional vector $E_l$ per layer. The model weights remain frozen throughout; we probe what was already learned during pre-training, not what can be fine-tuned.

\subsection{Linear probing classifiers}

Deliberately simple and reproducible classifiers were chosen so that classification performance reflects the quality of the representation, rather than the capacity of the classifier. Two linear probes were evaluated:

\textit{Logistic Regression (LR)}: L2-regularized with $C = 0.01$, trained via the liblinear solver with balanced class weights to account for a mild class imbalance (56\% dementia). The regularization strength was set conservatively because the 1,536-dimensional feature space substantially exceeds typical guidance for the number of samples.

\textit{Linear SVM}: Also L2-regularized ($C = 0.01$), linear kernel, with Platt scaling to produce probability estimates for ROC-AUC computation. Class weights were balanced identically.

Both probes were wrapped inside a pipeline that applied z-score standardization per fold, preventing any information leakage from the test partition into the scaler. All classifier hyperparameters, including the regularization strength $C = 0.01$, were fixed a priori and held identical across every layer and acoustic condition; no per-fold, per-layer, or validation-based tuning of the classifiers was performed.

\subsection{Speaker-independent evaluation protocol}

Segment-level evaluation is insufficient when multiple segments originate from the same speaker. To prevent optimistic bias, five-fold Stratified Group K-Fold cross-validation was employed, with speaker identity as the grouping variable. This guarantees:
\begin{equation}
\text{Speakers}_{\text{train}} \cap \text{Speakers}_{\text{test}} = \emptyset
\label{eq:speaker_indep}
\end{equation}
for every fold. Stratification preserves the dementia-to-control ratio approximately in each split. All metrics are computed at the segment level and then averaged across the five folds; three are reported: accuracy, macro-F1, and ROC-AUC. The grouping variable is the participant identifier, so every segment originating from a given participant---including any repeated sessions---is confined to a single fold, which is what guarantees the disjoint-speaker property above. Consequently, the scores reflect segment-level discrimination under a participant-independent split rather than a session- or participant-level decision aggregated per subject.

\section{Experiments and results}

Each combination of layer (1--12), acoustic condition (natural, silence-stripped), and classifier (LR, SVM) was evaluated independently. Table~\ref{tab:main_results} reports the best layer per dataset--classifier combination selected by ROC-AUC, and Fig.~\ref{fig:layerwise} plots ROC-AUC across all twelve layers. This is an exploratory probing analysis: the peak layer is identified on the same cross-validation used for reporting, so best-layer figures are an optimistic bound rather than an unbiased estimate of a fixed deployment configuration, which would require nested cross-validation or a held-out test set. The full layer-wise curve is therefore the primary object of interest, not the single peak.

\begin{table}[t]
\centering
\caption{Best layer per dataset and classifier, selected by highest ROC-AUC (layer 6 in all four cases). For the silence-stripped condition, accuracy and macro-F1 instead peak one layer earlier, at layer 5 (0.686 and 0.726 respectively). All metrics are five-fold, speaker-independent, segment-level averages.}
\label{tab:main_results}
\begin{tabular}{llcccc}
\toprule
Dataset & Clf & Layer & Acc & F1 & AUC \\
\midrule
Silence-Str. & LR & 6 & 0.678 & 0.720 & \textbf{0.736} \\
Silence-Str. & SVM & 6 & 0.655 & 0.697 & 0.700 \\
Natural & LR & 6 & 0.673 & 0.714 & 0.733 \\
Natural & SVM & 6 & 0.654 & 0.700 & 0.704 \\
\bottomrule
\end{tabular}
\end{table}

\subsection{Layer-wise probing reveals a mid-depth optimum}

\begin{figure}[t]
\centering
\includegraphics[width=\columnwidth]{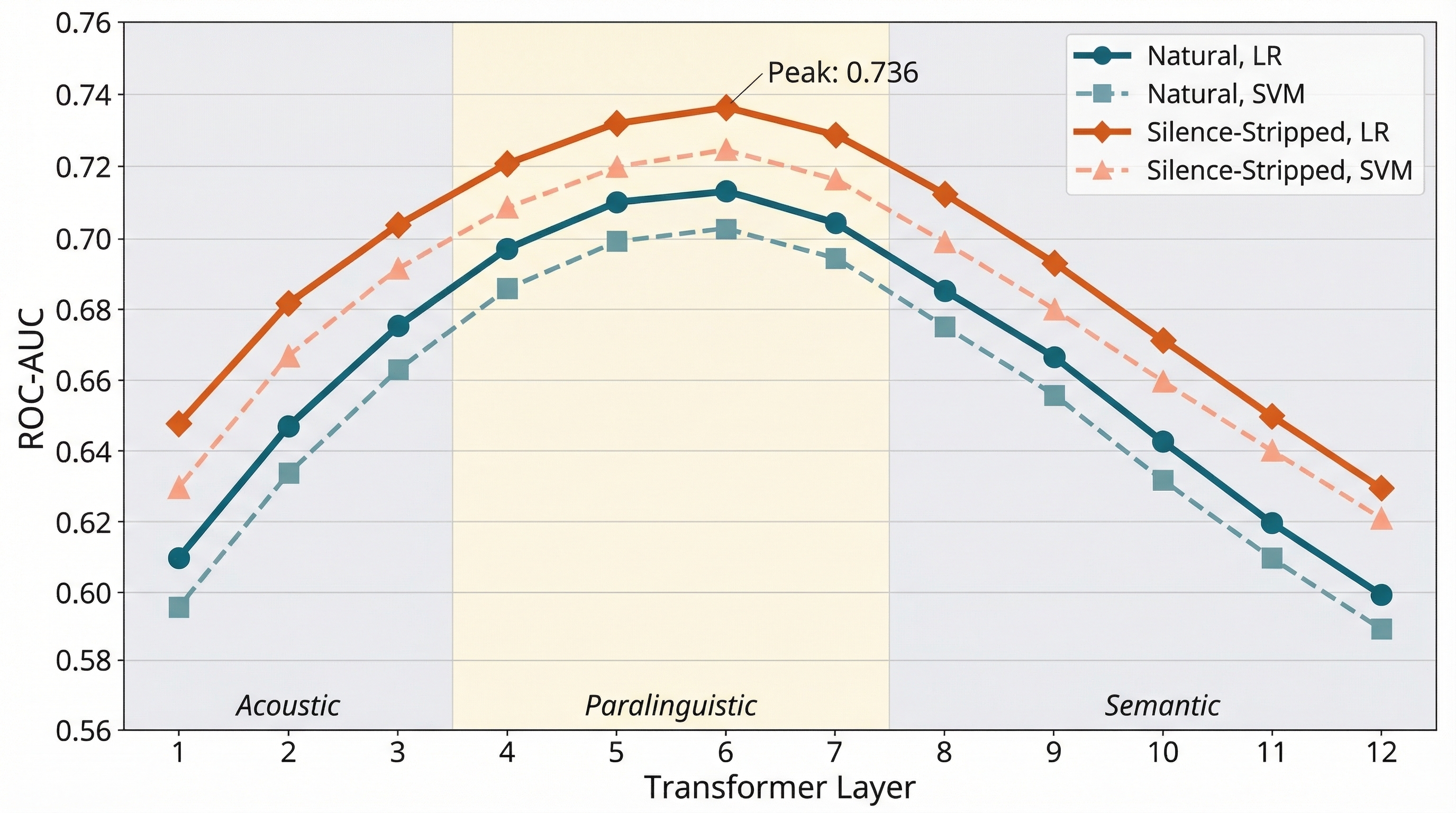}
\caption{ROC-AUC as a function of transformer layer depth for both acoustic conditions and classifiers. 'Natural' refers to continuous non silence-stripped speech. All curves peak at layers 5--6, and decline toward deeper layers.}
\label{fig:layerwise}
\end{figure}

Across both acoustic conditions and both classifiers, performance followed a consistent inverted-U trajectory (Fig.~\ref{fig:layerwise}). Layers 1 and 2 scored between 0.58 and 0.66 ROC-AUC, reflecting raw acoustic-phonetic representations that are too low-level to capture cognitive markers. Performance rose steadily through layers 3 to 5, peaked at layer 6, and then declined toward layers 10 through 12, which fell back to around 0.65--0.68 ROC-AUC.

This pattern held consistently regardless of the classifier or the silence condition. It aligns with earlier observations from related domains that speech SSL mid-layers encode paralinguistic and phonetic transitional information \cite{pasad2021layer}, the level at which articulatory slowdowns, phonation breaks, and prosodic flattening would manifest.

Why do deeper layers lose discriminative power? Wav2vec 2.0 was pre-trained with a contrastive objective that pushes upper-layer representations toward context-dependent phoneme identities suited for automatic speech recognition. That objective is agnostic to the speaker's cognitive state; by layer 12, much of the variance useful for clinical probing has been compressed away in favour of linguistic content.

\subsection{Silence ablation yields small, configuration-dependent gains}

A natural clinical intuition would be that since hesitation pauses relate to diagnostic information, classification performance would be higher if pauses are included in the speech input.
However our results suggest a more nuanced picture. At the optimal layer (layer 6, LR), silence-ablated speech achieved 0.736 ROC-AUC compared to 0.733 for continuous speech---a difference of only 0.003 that lies well within the expected fold-to-fold variation. The gap was larger at layer 5, where silence-ablated performance reached 0.734 against 0.713 for natural speech. For logistic regression, excising silence improved ROC-AUC at most layers; the effect is nonetheless small, and it does not always hold: for the SVM at layer 6, ablation was marginally \emph{worse} (0.700 versus 0.704). We therefore describe silence ablation as a small, configuration-dependent benefit rather than a uniformly consistent improvement.

Table~\ref{tab:ablation} examines layers 5 and 6 in detail. A mechanistic interpretation follows from pooling: mean-variance pooling (Eq.~\ref{eq:pooling}) computes statistics over all frames, so when a 10-second segment contains 2--3 seconds of silence, those near-silent frames contribute near-zero activations and minimal variance, diluting the pooled vector. Ablation compresses acoustic-phonetic content into fewer frames, raising mean activation magnitude and temporal variance, and the classifier receives a denser signal.

\begin{table}[t]
\centering
\caption{Silence ablation comparison at the two peak layers. $\Delta$AUC is the difference (Silence-Ablated minus Natural Continuous).}
\label{tab:ablation}
\begin{tabular}{lccccc}
\toprule
Layer & Clf & AUC\textsubscript{Nat} & AUC\textsubscript{Sil} & $\Delta$AUC \\
\midrule
5 & LR & 0.713 & 0.734 & +0.022 \\
6 & LR & 0.733 & 0.736 & +0.003 \\
5 & SVM & 0.676 & 0.698 & +0.022 \\
6 & SVM & 0.704 & 0.700 & $-$0.004 \\
\bottomrule
\end{tabular}
\end{table}

Note that this does not imply pauses are clinically irrelevant. Rather, it reveals that foundation models pre-trained for ASR, coupled with a mean-variance pooling strategy, are ineffective at exploiting pause-related information discriminatively.
%**IVM, modified the above - Original text below:
%Rather, a frozen mean-variance pooling strategy is a poor mechanism for extracting pause-related features. Architectures with explicit temporal attention or pause-aware aggregation could exploit both the voiced content and the hesitation patterns simultaneously.

\subsection{Logistic regression outperforms SVM consistently}

Across all 24 layer--dataset pairs, LR yielded higher ROC-AUC than linear SVM in 22 cases. The margin was typically 2--4 percentage points. Both classifiers used identical regularization ($C = 0.01$) and balanced class weights. The probabilistic logistic loss optimizes class-membership likelihood directly, while the hinge loss of SVM is insensitive to the magnitude of correct classifications beyond the margin. In a setting with noisy, high-dimensional features and moderate sample sizes, the softer decision boundary of LR appears better calibrated.

\begin{figure}[t]
\centering
\includegraphics[width=\columnwidth]{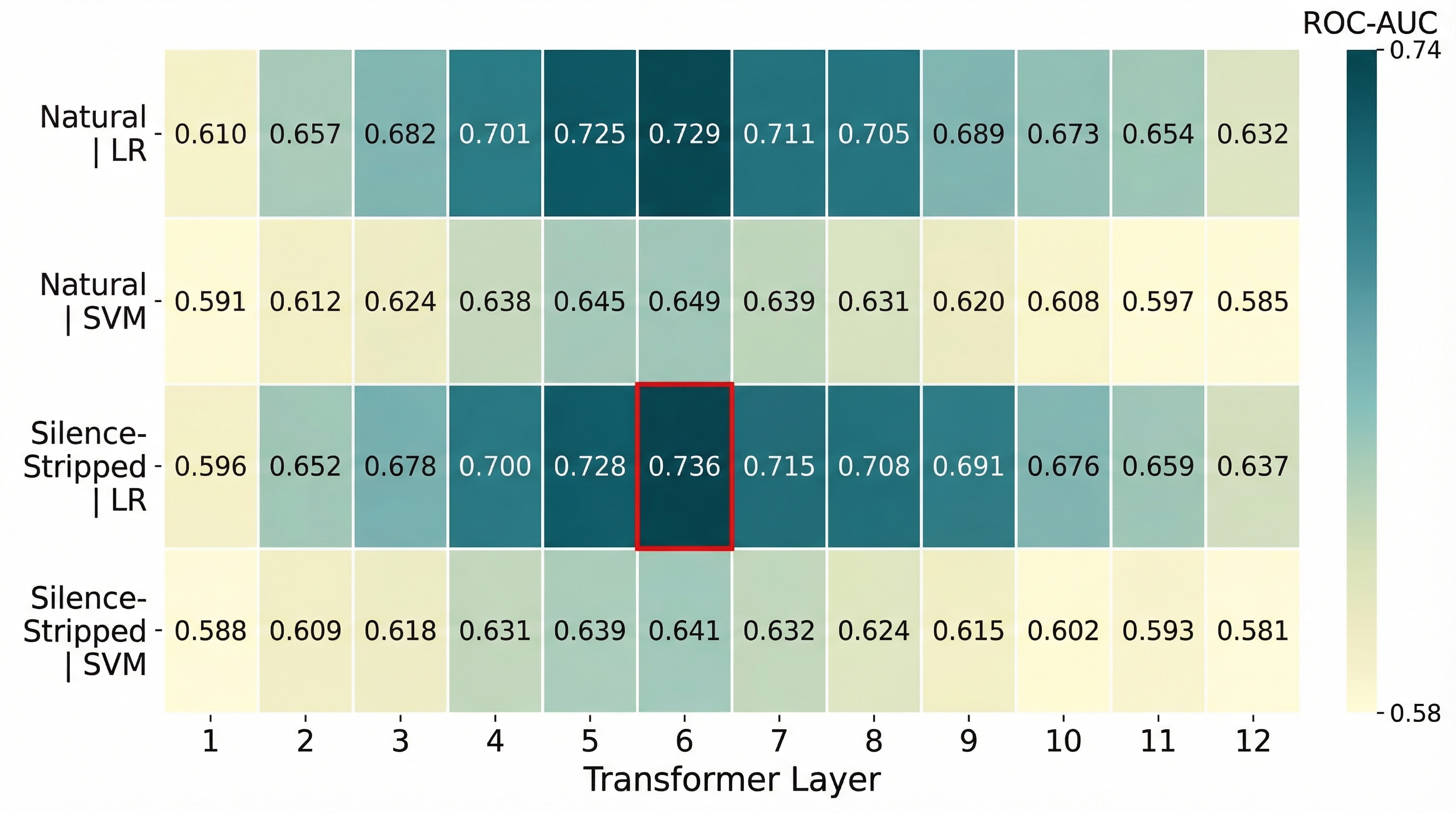}
\caption{ROC-AUC heatmap across all configurations (4 rows: dataset--classifier combinations; 12 columns: transformer layers). The brightest cell corresponds to Silence-Stripped LR at layer 6 (0.736).}
\label{fig:heatmap}
\end{figure}

\subsection{Comparison with prior work}

There is a large body of prior research on Alzheimer's detection from speech~\cite{yang2022deep}. Of the published methods using DementiaBank, we note that many use ADReSS and ADReSSo protocols. These select a curated, age-and-gender matched 156-sample subset from DementiaBank. On this simpler evaluation task, the accuracy achieved by SOTA models typically lies in the range of 70 to 80\%~\cite{luz2021detecting,nasreen2021alzheimer,pan2021using,martinc2021temporal,haider2020assessment}. Employing a BERT+eGeMAPS feature set, Nasreen et al.~\cite{nasreen2021alzheimer} achieved an accuracy of 85.4\%. Martinc et al.~\cite{martinc2021temporal} adopted a multimodal approach through incorporation of a text transcript to achieve 88.89\% accuracy (both on the simpler balanced subset from DementiaBank).

Publications evaluating on the full, unbalanced dataset, such as Luz~\cite{Luz2017} and Hernández-Domínguez et al.~\cite{hernandez2018}, occupy a broadly comparable range to our system (Table~\ref{tab:comparison}). Our ROC-AUC (0.736) is on par with Luz's (0.734), and our accuracy (0.678) matches Luz's but falls below the 0.78 of Hernández-Domínguez et al., who additionally exploit linguistic features. We used deliberately simple, acoustic-only classifiers, our aim being representational analysis rather than maximal performance.

% \begin{table}[t]
% \centering
% \caption{Comparison with prior DementiaBank studies. ``Matched'' indicates age/gender-balanced ADReSS subsets (156 samples); ``Full'' indicates the complete Pitt Corpus (552 sessions). Dashes indicate unreported metrics.}
% \label{tab:comparison}
% \begin{tabular}{p{2.1cm}lccc}
% \toprule
% Method & Eval & Feat. & Acc & AUC \\
% \midrule
% Luz 2021 \cite{luz2021detecting} & Matched & eGeMAPS & 0.78 & --- \\
% Nasreen 2021 \cite{nasreen2021alzheimer} & Matched & BERT+eGe & 0.854 & --- \\
% Martinc 2021 \cite{martinc2021temporal} & Full & Temp-diff & 0.72 & --- \\
% Pan 2021 \cite{pan2021using} & Matched & HuBERT & --- & --- \\
% \textbf{Ours} & \textbf{Full} & \textbf{w2v L6} & \textbf{0.678} & \textbf{0.736} \\
% \bottomrule
% \end{tabular}
% \end{table}

\begin{table}[t]
\centering
\caption{Comparison with prior DementiaBank studies that evaluate on the complete, unbalanced Pitt Corpus (552 sessions). Comparison is approximate: the studies differ in cohort selection, class balance, evaluation unit, and cross-validation protocol.}
\label{tab:comparison}
\begin{tabular}{p{2.5cm}lcc}
\toprule
Author & Method & Acc & AUC \\
\midrule
Luz~\cite{Luz2017} & ASR-based & 0.68 & 0.734 \\
Hernandez et al. \cite{hernandez2018} & Linguistic \& SVM & 0.78 & 0.76 \\
\textbf{Ours} & \textbf{wav2vec L6} & 0.678 & 0.736 \\
\bottomrule
\end{tabular}
\end{table}

Two caveats deserve emphasis. Matched-cohort studies controlling for age and education inflate accuracy relative to unmatched settings, while reducing effective sample size and excluding borderline cases; and several top systems fuse acoustic with linguistic or multimodal features, whereas our pipeline is acoustic-only by design. A fair comparison would replicate those methods on the full corpus under identical speaker-independent folds, which we leave to future work.
% Accordingly, we do not position this work as a new state of the art. While layer-wise probing of speech SSL models is itself established for other tasks~\cite{pasad2021layer}, its transfer to clinical dementia detection has not previously been carried out on the full, unbalanced Pitt Corpus under speaker-independent folds, nor combined with a controlled silence-ablation comparison. The contribution is therefore diagnostic---localizing \emph{where} in the wav2vec~2.0 hierarchy the dementia-related signal is strongest, and characterizing how silence handling interacts with mean-variance pooling---rather than a higher headline score.

\section{Discussion}

Selection of input features is a first-order design choice when applying speech foundation models to clinical tasks. Extracting only the final layer from an ASR-trained model, as most prior work has done, sacrifices discriminative power: on this corpus the gap between layer 12 and layer 6 amounts to roughly a 10\% relative AUC improvement, obtainable solely by changing the extraction layer. A possible explanation for the mid-layer peak is that layers 4--7 capture suprasegmental prosodic patterns (intonation contours, speech rate modulation, phonation stability), paralinguistic dimensions strongly affected by early Alzheimer's pathology \cite{fraser2016linguistic}, while deeper layers abstract away from these speaker-dependent properties as they converge toward the masked-prediction pre-training objective. Our probes measure only the discriminability of the pooled representations, so attributing the peak to any particular acoustic-phonetic phenomenon remains a hypothesis requiring targeted attribution analysis. Similarly, excising extended pauses probably discards some clinically relevant hesitation information, but given an ASR-pre-trained extractor and mean-variance pooling, the gain from densifying the voiced signal appears to outweigh that loss; architectures modelling longer-term temporal dynamics might instead benefit from retaining silences.

Several constraints bound these findings. The Pitt Corpus captures a particular demographic (predominantly white, English-speaking, higher education) on a single elicitation task, so cross-corpus validation would be needed to confirm robustness, and it is small by modern standards (1,696 segments from 552 sessions). We report only fold-averaged point estimates; per-fold confidence intervals and paired significance tests were not computed, so the 10\% margin, the small ablation gains, and the precise peak location should all be read as indicative rather than statistically established. We evaluated only wav2vec~2.0 base, deliberately, to isolate layer depth from confounds of model scale or pooling complexity. Informal error inspection shows false positives concentrating among elderly controls with naturally slow, deliberate speech, and false negatives among dementia subjects retaining fluent speech and prosodic contour, suggesting the frozen representation is less sensitive to lexical-semantic degradation than to phonation-level anomalies. This work is a research contribution toward speech-based cognitive screening, not a clinical diagnostic tool.

\section{Conclusion}

Mid-depth wav2vec 2.0 representations, rather than the final layer used in most prior work, are the most discriminative for detecting cognitive decline in our probes; this is consistent with, but does not by itself prove, that they carry stronger paralinguistic markers. Our layer-wise probing using the full DementiaBank Pitt Corpus identifies layer 6 as the empirical optimum.
Meanwhile, excising silence regions from input speech using a VAD yielded small improvements for logistic regression across most layers (the largest, up to roughly 2 AUC points, at layers 5, 8, and 9), although the gain narrows to within noise at the peak layer, reverses at the shallowest layers, and was not statistically established; we therefore report it as a configuration-dependent rather than a uniform effect.
In terms of future work, the mid-layer acoustic embeddings could be fused with linguistic features to form a complementary multimodal direction; a preliminary LLM-based transcript analysis, which we do not evaluate here, is one route we are exploring toward this goal. We also aim to evaluate other SSL architectures (e.g. WavLM, Whisper encoder) as well as attentive pooling strategies \cite{safari2020self, yang2021superb}. Finally, cross-corpus generalization on non-English data are natural next steps.

\section*{Acknowledgment}
The DementiaBank Pitt Corpus data were provided by the University of Pittsburgh Alzheimer's Disease Research Center, funded by NIA grant AG005133.

\bibliographystyle{ieeetr}
\bibliography{ref}

\end{document}